\documentclass[aps,prl,reprint,twocolumn,superscriptaddress]{revtex4}
\usepackage{graphicx}
\usepackage{dcolumn}
\usepackage{bm}
\usepackage{bbm}
\usepackage{booktabs}
\usepackage{siunitx}
\usepackage{ mathrsfs,amsmath,multirow} 
\usepackage{color}
\definecolor{dullblue}{rgb}{0,0.1,0.6}
\usepackage[colorlinks, linkcolor=dullblue, citecolor=blue, urlcolor=dullblue]{hyperref}
\newcommand{\originalfigure}[2]{%
  \IfFileExists{#1.pdf}{\includegraphics[width=#2]{#1.pdf}}{%
    \IfFileExists{#1.eps}{\includegraphics[width=#2]{#1.eps}}{%
      \fbox{\parbox[c][32mm][c]{0.85\linewidth}{\centering Original figure: \texttt{\detokenize{#1.eps}}}}}}}
\begin{document}
\title{Generation and Control of Terahertz Photon Correlations with Strong Quantum Light}
		
\author{ShiJun Wang}
	\affiliation{Wuhan Institute of Physics and Mathematics, Innovation Academy for Precision Measurement Science and Technology, Chinese Academy of Sciences, Wuhan 430071, China}
	\affiliation{School of Physical Sciences, University of Chinese Academy of Sciences, Beijing 100049, China}
	
	\author{XuanYang Lai}\email{xylai@hainanu.edu.cn}
 \affiliation{Center for Theoretical Physics, Hainan University, Haikou 570228, China}
	\affiliation{Wuhan Institute of Physics and Mathematics, Innovation Academy for Precision Measurement Science and Technology, Chinese Academy of Sciences, Wuhan 430071, China}	
	
	\author{XiaoJun Liu}\email{xjliu@wipm.ac.cn}
	\affiliation{Wuhan Institute of Physics and Mathematics, Innovation Academy for Precision Measurement Science and Technology, Chinese Academy of Sciences, Wuhan 430071, China}

\date{\today}

\begin{abstract}
Strong-field light–matter interactions provide a powerful route to intense and broadband terahertz (THz) radiation. However, how to generate photon correlations in THz radiation and subsequently control their strength remains an open question. Here, we theoretically demonstrate the generation and control of THz photon correlations by introducing bright squeezed vacuum (BSV) into a two-color driving field. With BSV in the second-harmonic field, the second-order THz photon correlation increases from 1 to approximately 3, marking the onset of photon bunching. Introducing BSV into the fundamental field raises  this correlation to approximately 12, producing much stronger bunching.  We establish a four-wave-mixing framework that quantitatively reproduces the numerical results and reveals how nonlinear mixing governs the transfer and enhancement of photon correlations from the driving field to the emitted THz radiation. This framework further predicts a rapid growth of photon correlations with increasing correlation order, in quantitative agreement with our numerical quantum calculations. These findings establish photon correlations as a controllable degree of freedom in THz generation and offer opportunities to tailor nonlinear THz–matter interactions  for spectroscopy and imaging.
\end{abstract}
\maketitle

Terahertz (THz) radiation occupies a unique spectral regime bridging electronics and photonics and has become an important platform for spectroscopy, imaging, communication, and sensing~\cite{John2005SST,Ulbricht2011RMP}. Strong-field light--matter interactions provide a powerful route to generating intense and broadband THz radiation~\cite{Kumar2025PRL,Fu2025PRL,HamsterPRL1993,Zhang2017NP,Zhang2012PRL,Karpowicz2009PRL,Li2024PNAS}.
Currently, strong-field-generated THz radiation, which contains a large number of photons, is predominantly described as a classical field, with studies focusing primarily on its macroscopic properties, such as intensity~\cite{Clerici2013PRL,Wang2024PRL}, spectrum~\cite{Kim2008NP,Kumar2025PRL}, polarization~\cite{Dai2009PRL,Alirezaee2025PRR}, and emission direction~\cite{Fu2025PRL}. However,
the photon correlations of such radiation have received  little attention.  These correlations can govern multiphoton THz--matter interactions and thus offer an additional degree of freedom for controlling nonlinear THz responses. It is therefore of fundamental interest to explore how photon correlations can be generated in THz radiation and how their strength can be controlled.

Recent advances in strong-field quantum optics have opened new possibilities for investigating the quantum properties of emitted radiation by employing intense quantum light as the driving field~\cite{Gorlach2023NP,Tzur2023NP}. Unlike conventional coherent laser fields, quantum light can exhibit strong photon-number fluctuations, which can influence light--matter interactions and consequently the quantum properties of the emitted radiation~\cite{QuantumOptics,Fang2023PRL,Dean2025PRA,Liu2025PRL,Dean2025PRL,Wang2025PRAL,FWang2025PRA}. For example, bright squeezed vacuum (BSV), a quantum light source with pronounced photon-number fluctuations~\cite{Manceau2019PRL,Kern2026Optica,Lyu2026US}, has been shown to substantially enhance the ionization rate through its strong photon correlations~\cite{Jiang2026Nature,Heimerl2025,Habibovic2025PRA,Wang2023PRA}. Recent studies of high-harmonic generation (HHG) driven by intense quantum light have demonstrated substantial modifications to the photon statistics of the emitted harmonics~\cite{Lemieux2025NP,Tzur2025}. More recently, a theoretical study has suggested that quantum-light driving can also modify the Wigner function and photon-number distribution of THz radiation~\cite{Wang2026PRA}. These advances naturally raise the question of whether intense quantum light can be employed to generate and control photon correlations in strong-field THz emission.

\begin{figure*}[t]
  \centering
  \includegraphics[width=0.72\textwidth]{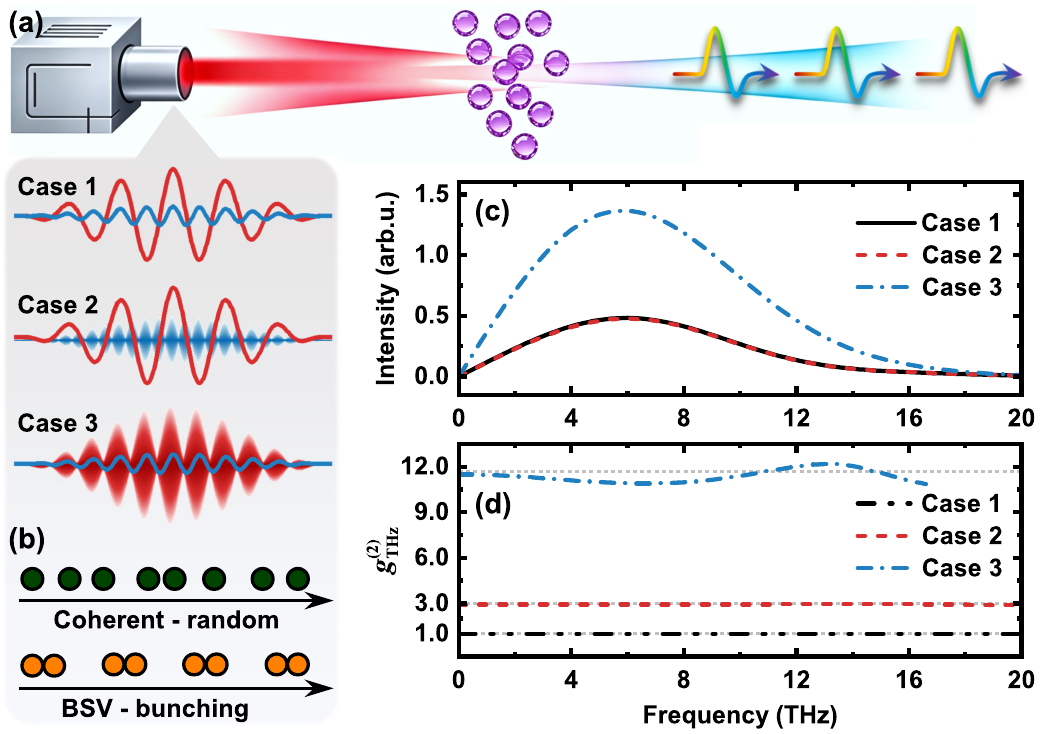} 
  \caption{Control of THz photon correlations with two-color driving. (a) The three driving configurations: both the FF and SHF are coherent (case~1), BSV replaces the SHF (case~2), or BSV replaces the FF (case~3). The mean intensity of each color is held fixed. (b) Photon statistics of coherent light and BSV. (c) Simulated THz energy spectra. (d) Corresponding second-order photon correlations $g_{\mathrm{THz}}^{(2)}$ of the emitted frequency modes.}
  \label{imag1}
\end{figure*}

In this work, we investigate the generation and control of photon correlations in strong-field THz emission driven by quantum light. We consider an atom driven by a two-color field, with BSV introduced into either the fundamental field (FF) or the second-harmonic field (SHF), as illustrated in Fig.~\ref{imag1}(a).
Keeping the mean intensity of each driving field fixed, we find that the two configurations yield markedly different THz photon correlations. For BSV in the SHF, the second-order THz photon correlation increases from 1 to approximately 3. For BSV in the FF, the second-order correlation reaches approximately 12, substantially exceeding that of the driving BSV itself. To uncover the origin of this striking difference, we establish a four-wave-mixing framework that quantitatively reproduces the numerical results and reveals that THz photon correlations originate from the transfer of photon correlations from the driving field, with the correlation strength governed by the number of BSV photons involved in the nonlinear mixing process.
This framework further predicts a rapid growth of THz photon correlations with increasing correlation order, in quantitative agreement with our numerical quantum calculations.
Our findings  identify  photon correlations as a controllable degree of freedom in strong-field THz generation.

We consider an atom initially in its ground state $|\phi\rangle$ and two independently prepared driving modes $\mathbf{k}_{[\omega,2\omega]}$, with all other electromagnetic modes initially in vacuum. The corresponding density matrix is written as $\rho_0=|\phi\rangle\langle\phi|\otimes \rho_{\text{drive}} \otimes_{\mathbf{k} \neq \mathbf{k}_{[\omega,2\omega]}} \left|0_{\mathbf{k}}\right\rangle\left\langle 0_{\mathbf{k}}\right|$, where the driving modes are described by $\rho_{\mathrm{drive}}=\rho_{\mathbf{k}_\omega}\otimes\rho_{\mathbf{k}_{2\omega}}$. In our simulation, the quantum light is applied either to  SHF or FF of the  two-color laser field, as illustrated in cases~2~and~3 of Fig.~\ref{imag1}(a). Using the positive-$P$ representation~\cite{Kim1989PRA}, the density matrix of the laser mode can be expressed as
\begin{equation}
	\rho_{\text{drive}} =\left|\gamma_{\mathbf{k}_i}\right\rangle \left\langle \gamma_{\mathbf{k}_i}\right|\otimes \int P(\alpha_{\mathbf{k}_j}, \beta_{\mathbf{k}_j}^*)
	\frac{\left|\alpha_{\mathbf{k}_j}\right\rangle \left\langle \beta_{\mathbf{k}_j}\right|}
	{\left\langle \beta_{\mathbf{k}_j} \mid \alpha_{\mathbf{k}_j} \right\rangle}
	\, d^2\alpha_{\mathbf{k}_j} \, d^2\beta_{\mathbf{k}_j},
\end{equation}
where $i$ and $j$ label the two laser modes $\omega$ and $2\omega$,  or $2\omega$ and $\omega$, the three states $\left|\gamma\right\rangle$, $\left|\alpha\right\rangle$ and $\left|\beta\right\rangle$ denote the coherent states, and
$
P(\alpha, \beta^*) = \frac{1}{4\pi}
\exp\!\left[-\frac{|\alpha - \beta|^2}{4}\right]
Q\!\left(\frac{\alpha + \beta}{2}\right)
$
with a Husimi $Q$ distribution.

\begin{figure*}[t]
	\centering
  \includegraphics[width=0.92\textwidth]{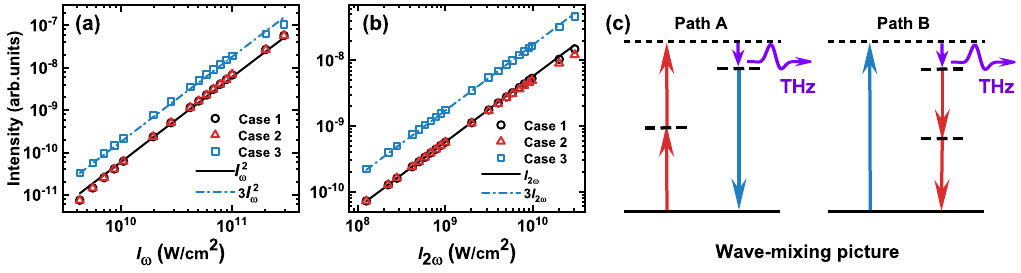} 	 
	\caption{Nonlinear mechanism of THz emission. Intensity scaling of the THz yield with the (a) FF and (b) SHF intensities. Black circles, red triangles, and blue squares denote the TDSE-based results for cases~1--3, respectively, and the dashed curves denote power-law fits. (c) Two possible four-wave-mixing pathways for THz generation, involving either the absorption of two FF photons and the emission of one SHF photon or the absorption of one SHF photon and the emission of two FF photons, accompanied in both cases by the emission of a THz photon.   The finite bandwidths of the FF and SHF pulses allow these mixing pathways to generate radiation at nonzero THz frequencies. }
	\label{imag2}
\end{figure*}

By evolving the above initial density matrix, we derive the reduced density matrix of the emitted radiation from the quantum dynamics of the coupled atom--field system. We introduce the relation between the electric-field amplitude and the coherent-state parameter, $\varepsilon_\alpha=2\kappa\alpha$, with $\kappa=\sqrt{\hbar\omega_{\mathbf{k}}/(2\epsilon_0 V)}$, where $V$ is the quantization volume. In the limit $V\to\infty$~\cite{Gorlach2023NP,Tzur2023NP}, tracing out the driving laser modes and the atomic degrees of freedom yields, within the coherent-source approximation, the reduced density matrix of the emitted radiation,
\begin{equation}
	\label{rholight2}
	\rho(t)=
	\int d^2\varepsilon_{\alpha_j}\,
	\mathcal{Q}(\varepsilon_{\alpha_j})
	\bigotimes_{\mathbf{k}\neq\mathbf{k}_{i,j}}
	\left|\mathrm{X}_{\mathbf{k}}^{\gamma_i,\alpha_j}(t)\right\rangle
	\left\langle\mathrm{X}_{\mathbf{k}}^{\gamma_i,\alpha_j}(t)\right|.
\end{equation}
Here, $\left|\mathrm{X}_{\mathbf{k}}^{\gamma_i,\alpha_j}(t)\right\rangle$ denotes the coherent state of the emitted mode $\mathbf{k}$ generated by the atom driven by a two-color coherent laser field with coherent-state amplitudes $\gamma_i$ and $\alpha_j$. The corresponding coherent-state amplitude in the interaction picture is given by
$
\mathrm{X}_{\mathbf{k}}^{\gamma_i,\alpha_j}(t)
=
-\frac{i }{\hbar} \kappa
\chi_{\mathbf{k}}^{\gamma_i,\alpha_j}(t),
$
where $\chi_{\mathbf{k}}^{\gamma_i,\alpha_j}(t)=\int_{t_0}^{t}d^{\gamma_i,\alpha_j}(t')e^{i\omega_{\mathbf{k}}t'}dt'$ is the Fourier component of the atomic dipole moment obtained by solving the time-dependent Schr\"odinger equation (TDSE), with the polarization projection onto mode $\mathbf{k}$ implicit. The function $\mathcal{Q}(\varepsilon_\alpha)=\lim_{V\to\infty}(4\kappa^2)^{-1}Q(\varepsilon_\alpha/2\kappa)$ describes the statistical distribution of the driving electric-field amplitudes. For BSV, it can be approximated as~\cite{Gorlach2023NP}
\begin{equation}
	\mathcal{Q}(\varepsilon_\alpha)=
	\frac{1}{\sqrt{2\pi|\bar{\varepsilon}|^2}}
	\exp\left[-\frac{|\varepsilon_{\alpha_y}|^2}{2|\bar{\varepsilon}|^2}\right]
	\delta(\varepsilon_{\alpha_x}),
\end{equation}
where $|\bar{\varepsilon}|^2=4\kappa^2\sinh^2r_s$ characterizes the electric-field fluctuations, with $r_s$ being the squeezing parameter~\cite{Tzur2023NP}.

Using the reduced density matrix in Eq.~(\ref{rholight2}), we calculate the spectrum and photon correlations of the emitted THz radiation. The expectation value of an observable $\hat{\mathcal{O}}$ is given by $\langle\hat{\mathcal{O}}\rangle=\mathrm{Tr}[\hat{\mathcal{O}}\rho(t)]$~\cite{QuantumOptics}. By taking $\hat{\mathcal{O}}=\hat{a}_{\mathbf{k}}^\dagger\hat{a}_{\mathbf{k}}$, we obtain the mean photon number of the emitted mode $\mathbf{k}$ as
$\langle\hat{a}_{\mathbf{k}}^\dagger\hat{a}_{\mathbf{k}}\rangle=\int d^2\varepsilon_{\alpha_j}\,\mathcal{Q}(\varepsilon_{\alpha_j})|\mathrm{X}_{\mathbf{k}}^{\gamma_i,\alpha_j}|^2$.
Taking into account the photon energy and the density of radiation modes, we obtain the angle-integrated THz energy spectrum,
\begin{equation}
	\label{spectra}
	S(\omega)=
	\frac{\omega^4}{6\pi^2c^3\epsilon_0}
	\int d^2\varepsilon_{\alpha_j}\,
	\mathcal{Q}(\varepsilon_{\alpha_j})
	\left|\chi^{\gamma_i,\alpha_j}(\omega)\right|^2.
\end{equation}
To characterize the photon correlations in the emitted THz radiation, we calculate the normalized $n$th-order photon correlation function~\cite{Glauber1963PR}, defined as
$g_{\mathrm{THz}}^{(n)}=\langle(\hat{a}_{\mathbf{k}}^\dagger)^n\hat{a}_{\mathbf{k}}^n\rangle/\langle\hat{a}_{\mathbf{k}}^\dagger\hat{a}_{\mathbf{k}}\rangle^n$.
Using Eq.~(\ref{rholight2}), we obtain
\begin{equation}
	\label{g2}
	g_{\mathrm{THz}}^{(n)}(\omega)=
	\frac{
		\int d^2\varepsilon_{\alpha_j}\,
		\mathcal{Q}(\varepsilon_{\alpha_j})
		\left|\chi_{\mathbf{k}}^{\gamma_i,\alpha_j}\right|^{2n}
	}{
		\left[
		\int d^2\varepsilon_{\alpha_j}\,
		\mathcal{Q}(\varepsilon_{\alpha_j})
		\left|\chi_{\mathbf{k}}^{\gamma_i,\alpha_j}\right|^2
		\right]^n
	}.
\end{equation}
For $n=2$, $g_{\mathrm{THz}}^{(2)}$ characterizes the second-order photon correlations, with $g_{\mathrm{THz}}^{(2)}>1$ indicating photon bunching.

We simulate the atomic response using the effective potential $V(x)=-0.3\exp(-x^2/1.202)$ in atomic units, corresponding to an ionization potential of $2.428$~eV~\cite{ZhouPRA2009}. Similar effective potentials have been used to investigate laser-driven dynamics in semiconductor-like systems~\cite{Atanasov1996PRL,Hache1998IEEE,Duc2005PRL}. The FF has a mean peak intensity of $3.5\times10^{10}$~W/cm$^2$, a wavelength of $800$~nm, and a $\sin^2$ pulse envelope spanning 60 fundamental optical cycles. The amplitude ratio  of the SHF and FF is 0.04, with zero phase delay in the driving-waveform convention.

Figure~\ref{imag1}(c) compares the THz spectra for the three driving configurations. With coherent light in both colors (case~1), we obtain a well-defined THz spectral peak, consistent with previous two-color-driven THz studies~\cite{Clerici2013PRL,ZhouPRA2009}. Replacing the SHF with BSV (case~2) leaves the mean emission spectrum nearly unchanged. In contrast, replacing the FF with BSV (case~3) enhances the THz yield by approximately a factor of three.

The photon correlations in Fig.~\ref{imag1}(d) reveal a striking contrast among the three driving configurations. For coherent driving (case~1), $g^{(2)}_{\mathrm{THz}}=1$ over the entire spectral range considered, consistent with the property of coherent light. In case~2, replacing the SHF with BSV increases $g^{(2)}_{\mathrm{THz}}$ to approximately 3, indicating pronounced photon bunching. An even more striking effect is observed in case~3, where introducing BSV into the FF increases $g^{(2)}_{\mathrm{THz}}$ to approximately 12, about four times the second-order correlation of the incident BSV, revealing pronounced photon superbunching. These results demonstrate that the strength of THz photon correlations can be effectively controlled by selecting which driving field is prepared in the BSV state. Moreover, the substantial enhancement of THz photon correlations beyond those of the driving BSV in case~3 suggests that the nonlinear mixing process can amplify photon correlations during their transfer from the driving field to the emitted radiation.

To understand the different effects of BSV in the two colors, we examine the intensity scaling of THz generation.
Figures~\ref{imag2}(a) and \ref{imag2}(b) show the THz spectral intensity at 6~THz as a function of the FF and SHF intensities, respectively, for all three driving configurations.   Remarkably, all three cases exhibit the same intensity scaling: the THz yield scales quadratically with the FF intensity and linearly with the SHF intensity, indicating that the underlying nonlinear process involves two FF photons and one SHF photon, regardless of the photon statistics of the driving fields.
Fig. 2(c) illustrates two possible four-wave-mixing pathways consistent with the observed scaling. One involves the absorption of two FF photons and the emission of one SHF photon and one THz photon, while the other involves the absorption of one SHF photon and the emission of two FF photons and one THz photon. The finite bandwidths of the driving pulses allow both pathways to satisfy energy conservation for THz emission. Both pathways are consistent with the four-wave-mixing mechanism of THz generation driven by classical laser fields~\cite{Xie2006PRL}.

Within this wave-mixing picture, using the photon-correlation-dependent scaling of multiphoton processes in quantum light  \cite{MollowPR,Jechow2013NP,Spasibko2017PRL}, we obtain the quantum-light-driven THz intensity
\begin{equation}
	I_\mathrm{THz} \propto g^{(2)}_{\omega} I_\omega^2 \, g^{(1)}_{2\omega} I_{2\omega},
	\label{eq:scaling}
\end{equation}
where $I_{\left[\omega,2\omega,\mathrm{THz}\right]}$ and $g^{(n)}_{\left[\omega,2\omega\right]}$ denote the intensities and   correlation functions of the corresponding  modes, respectively. For coherent driving (case~1), $g_{\omega}^{(2)}=g_{2\omega}^{(1)}=1$, and thus Eq.~(\ref{eq:scaling}) reduces to the conventional scaling law for classical two-color-driven THz generation \cite{Xie2006PRL}. For BSV driving, the photon statistics exhibit strong correlations [see Fig.~\ref{imag1}(b)], characterized by $g^{(n)}_{\mathrm{BSV}}=(2n-1)!!$ \cite{Janszky1987PRA}. In case~2, replacing the SHF with BSV gives $g_{2\omega}^{(1)}=g^{(1)}_{\mathrm{BSV}}=1$. Consequently, the THz yield remains unchanged compared with coherent driving.
In contrast, in case~3, replacing the FF with BSV gives $g_{\omega}^{(2)}=g_{\mathrm{BSV}}^{(2)}=3$, leading to a threefold enhancement of the THz yield. These results agree well with the TDSE simulations shown in Fig.~\ref{imag1}(c).
Physically, in case~3, two BSV photons participate in the four-wave-mixing process. The strong photon correlation of BSV makes this two-photon process more likely to occur, thereby enhancing the THz yield.

The same nonlinear response determines the  THz photon correlations. For coherent driving (case~1), the emitted THz is in the coherent state with the $n$th-order correlation function $g^{(n)}_{\mathrm{THz}}=1$~\cite{QuantumOptics}.
In case~2, where the THz-generation pathway involves a single BSV photon, the correlation function reads
$g^{(n)}_{\mathrm{THz}} =
{\langle \hat{a}_{\mathrm{BSV}}^{\dagger n} \hat{a}_{\mathrm{BSV}}^n \rangle}/
{\langle \hat{a}_{\mathrm{BSV}}^{\dagger} \hat{a}_{\mathrm{BSV}} \rangle^n}$~\cite{Tzur2025}. Whereas in case~3, where two BSV photons participate in the THz-generation process, the correlation function becomes
$g^{(n)}_{\mathrm{THz}} =
{\langle \hat{a}_{\mathrm{BSV}}^{\dagger 2n} \hat{a}_{\mathrm{BSV}}^{2n} \rangle}/
{\langle \hat{a}_{\mathrm{BSV}}^{\dagger 2} \hat{a}_{\mathrm{BSV}}^2 \rangle^n} $ \cite{Tzur2025}.
After adopting the relation of $\langle \hat{a}_{\mathrm{BSV}}^{\dagger m} \hat{a}_{\mathrm{BSV}}^m \rangle \approx (2m-1)!!\,\langle \hat{a}_{\mathrm{BSV}}^{\dagger} \hat{a}_{\mathrm{BSV}} \rangle^m$ for strongly squeezed vacuum~\cite{Janszky1987PRA}, the $n$th-order correlation function can be rewritten as
\begin{equation}
	\label{gn_ana}
	g^{(n)}_{\mathrm{THz}} =
	\begin{cases}
		1, & \text{case~1}, \\
		(2n-1)!!, & \text{case~2}, \\
		\dfrac{(4n-1)!!}{3^n}, & \text{case~3}.
	\end{cases}
\end{equation}
For $n=2$, this yields $g^{(2)}_{\mathrm{THz}}=3$ for case~2 and $g^{(2)}_{\mathrm{THz}}\approx 11.7$ for case~3, in good agreement with the numerical results shown in Fig.~\ref{imag1}(d). This agreement supports the picture that nonlinear wave mixing transfers photon correlations from the driving BSV field to the emitted THz radiation. Moreover, the strength of the resulting correlations depends on how the THz intensity scales with the BSV intensity. Physically, when BSV is in the SHF, the scaling is linear, so the BSV intensity fluctuations are directly reflected in the emitted photon statistics. When BSV is in the FF, the quadratic scaling gives greater weight to high-intensity fluctuations, leading to stronger photon bunching in the emitted THz field.

\begin{figure}[t]
  \centering 
  \includegraphics[width=0.48\textwidth]{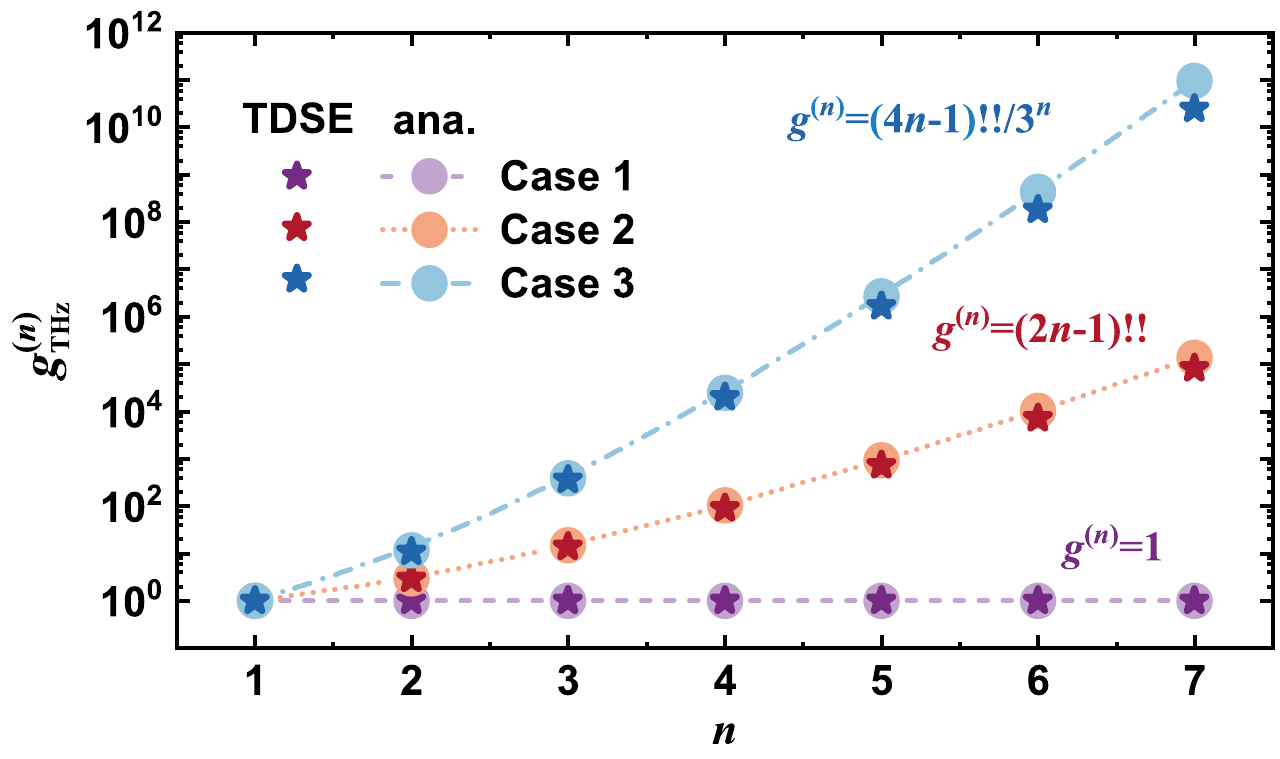}  
  \caption{THz photon correlation function $g_{\mathrm{THz}}^{(n)}$ as a function of the correlation order $n$. Stars denote TDSE-based results from Eq.~(\ref{g2}); circles denote the analytical predictions of Eq.~(\ref{gn_ana}).}
  \label{Figgn}
\end{figure}

We further examine the higher-order photon correlations of the emitted THz radiation within the four-wave-mixing framework. Figure~\ref{Figgn} shows $g_{\mathrm{THz}}^{(n)}$ as a function of the correlation order $n$. The analytical predictions (circles) agree closely with the TDSE-based results (stars) over the full range of orders considered, showing that the wave-mixing model also captures the higher-order photon statistics of the emitted radiation. For coherent driving (case~1), $g_{\mathrm{THz}}^{(n)}=1$ at every order shown. With BSV in either driving field (cases~2 and 3), $g_{\mathrm{THz}}^{(n)}$ exceeds unity for $n>1$ and grows rapidly with $n$. As discussed above, nonlinear wave mixing transfers photon correlations from the driving BSV to the emitted THz field. As $n$ increases, the THz correlations depend on higher-order photon correlations of the driving BSV. Since the BSV correlations grow rapidly with order~\cite{Janszky1987PRA}, $g_{\mathrm{THz}}^{(n)}$ also increases rapidly with $n$.

In summary, we have demonstrated a mechanism for generating and controlling photon correlations in  strong-field THz emission, by employing BSV light into a two-color driving field.
Our quantum calculations show that with BSV in the second-harmonic field, the second-order THz photon correlation increases from 1 to approximately 3, marking the onset of photon bunching. Introducing BSV into the fundamental field raises this correlation to approximately 12, producing much stronger bunching.  We establish a four-wave-mixing framework that reveals how nonlinear mixing governs the transfer and enhancement of photon correlations from the driving field to the emitted THz radiation.
This framework further reveals a rapid increase in higher-order THz photon correlations, in quantitative agreement with the quantum calculations, demonstrating pronounced multiphoton bunching.

Looking ahead, the ability to tailor THz photon correlations introduces   a new degree of freedom for controlling nonlinear THz--matter interactions. Strong photon correlations offer the prospect of enhancing multiphoton responses without  increasing the mean field intensity~\cite{MollowPR,Jechow2013NP,Spasibko2017PRL}, opening new opportunities for nonlinear THz spectroscopy and imaging. In particular, the ability to access nonlinear responses at reduced field intensities is attractive for probing fragile materials  \cite{Tien1999PRL,Helmch2005NM,Horton2013NP} and biological systems while minimizing radiation-induced damage. Our work thus opens a new avenue for exploiting the quantum properties of THz radiation in nonlinear spectroscopy and imaging.

This work is supported by the Quantum Science and Technology-National Science and Technology Major Project (Grant No. 2025ZD0301000), the National Natural Science Foundation of China (Nos. 12274420, 12121004, 12547103 and 12450403), and the Strategic Priority Research Program of the Chinese Academy of Sciences (No. XDB0920000).



\begin{thebibliography}{99}

\bibitem{John2005SST}J. F. Federici, B. Schulkin, F. Huang, D. Gary, R. Barat, F. Oliveira, and D. Zimdars, THz imaging and sensing for security applications---explosives, weapons and drugs, \href{https://doi.org/10.1088/0268-1242/20/7/018}{Semicond. Sci. Technol. \textbf{20}, S266 (2005)}.

\bibitem{Ulbricht2011RMP} R. Ulbricht, E. Hendry, J. Shan, T. F. Heinz, and M. Bonn, Carrier dynamics in semiconductors studied with time-resolved terahertz spectroscopy, \href{https://doi.org/10.1103/RevModPhys.83.543}{Rev. Mod. Phys. \textbf{83}, 543 (2011)}.



\bibitem{Kumar2025PRL}M. Kumar, B. Ersfeld, J. Lee, D. Park, S. Kim, I. Nam, M. Kim, S. Jeon, D. A. Jaroszynski, H. Suk, and M. S. Hur, Narrowband terahertz emission from a plasma oscillator imbedded in a plasma density gradient, \href{https://doi.org/10.1103/PhysRevLett.134.015001}{Phys. Rev. Lett. \textbf{134}, 015001 (2025)}.

\bibitem{Fu2025PRL}S. Fu, B. Groussin, Y. Liu, A. Mysyrowicz, V. Tikhonchuk, and A. Houard, Steering laser-produced THz radiation in air with superluminal ionization fronts, \href{https://doi.org/10.1103/PhysRevLett.134.045001}{Phys. Rev. Lett. \textbf{134}, 045001 (2025)}.


\bibitem{Li2024PNAS}Z. L. Li and X. B. Bian, Terahertz radiation induced by shift currents in liquids, \href{https://doi.org/10.1073/pnas.2315297121}{Proc. Natl. Acad. Sci. USA 121, e2315297121 (2024)}.

\bibitem{Zhang2017NP}X. C. Zhang, A. Shkurinov, and Y. Zhang, Extreme terahertz science, \href{https://doi.org/10.1038/nphoton.2016.249}{Nat. Photon. \textbf{11}, 16 (2017)}.

\bibitem{Zhang2012PRL}D. Zhang, Z. L\"{u}, C. Meng, X. Du, Z. Zhou, Z. Zhao, and J. Yuan, Synchronizing  terahertz wave generation with attosecond bursts, \href{https://doi.org/10.1103/PhysRevLett.109.243002}{Phys. Rev. Lett. \textbf{109}, 243002 (2012)}.

\bibitem{Karpowicz2009PRL}N. Karpowicz and X. C. Zhang, Coherent terahertz echo of  tunnel ionization in gases, \href{https://doi.org/10.1103/PhysRevLett.102.093001}{Phys. Rev. Lett. \textbf{102}, 093001 (2009)}.





\bibitem{HamsterPRL1993}H. Hamster, A. Sullivan, S. Gordon, W. White, and R. W. Falcone, Subpicosecond, electromagnetic pulses from intense laser-plasma interaction, \href{https://doi.org/10.1103/PhysRevLett.71.2725}{Phys. Rev. Lett. \textbf{71}, 2725 (1993)}.







\bibitem{Wang2024PRL}L. Wang, Z. Zhang, S. Chen, Y. Chen, X. Hu, M. Zhu, W. Yan, H. Xu, L. Sun, M. Chen, F. Liu, L. Chen, J. Zhang, and Z. Sheng, Millijoule terahertz radiation from laser wakefields in nonuniform plasmas, \href{https://doi.org/10.1103/PhysRevLett.132.165002}{Phys. Rev. Lett. \textbf{132}, 165002 (2024)}.


\bibitem{Clerici2013PRL}M. Clerici, M. Peccianti, B. E. Schmidt, L. Caspani, M. Shalaby, M. Gigu\`{e}re, A. Lotti, A. Couairon, F. L\'{e}gar\'{e}, T. Ozaki, D. Faccio, and R. Morandotti, Wavelength scaling of terahertz generation by gas ionization, \href{https://doi.org/10.1103/PhysRevLett.110.253901}{Phys. Rev. Lett. \textbf{110}, 253901 (2013)}.



\bibitem{Kim2008NP}K. Y. Kim, A. J. Taylor, J. H. Glownia, and G. Rodriguez, Coherent control of terahertz supercontinuum generation in ultrafast laser-gas interactions, \href{https://doi.org/10.1038/nphoton.2008.153}{Nat. Photon. 2, 605 (2008)}.


\bibitem{Alirezaee2025PRR}H. Alirezaee, S. Skupin, V. Vaicaitis, A. Demircan, I. Babushkin, L. Berg\'{e}, and U. Morgner, Universal properties of locally generated terahertz waveforms from polarization-controlled two- and multicolor ionizing fields, \href{https://doi.org/10.1103/dj4k-q4x2}{Phys. Rev. Research \textbf{7}, 033057 (2025)}.






\bibitem{Dai2009PRL}J. M. Dai, N. Karpowicz, and X. C. Zhang, Coherent polarization control of terahertz waves generated from two-color laser-induced gas plasma, \href{https://doi.org/10.1103/PhysRevLett.103.023001}{Phys. Rev. Lett. \textbf{103}, 023001 (2009)}.

\bibitem{Gorlach2023NP}A. Gorlach, M. Even Tzur, M. Birk, M. Kr\"{u}ger, N. Rivera, O. Cohen, and I. Kaminer, High-harmonic generation driven by quantum light, \href {https://doi.org/10.1038/s41567-023-02127-y}{Nat. Phys. \textbf{19}, 1689 (2023)}.

\bibitem{Tzur2023NP}M. Even Tzur, M. Birk, A. Gorlach, M. Kr\"{u}ger, I. Kaminer, and O. Cohen, Photon-statistics force in ultrafast electron dynamics, \href{https://doi.org/10.1038/s41566-023-01209-w}{Nat. Photon. \textbf{17}, 501 (2023)}.

\bibitem{QuantumOptics}M. O. Scully and M. S. Zubairy, \textit{Quantum Optics} (Cambridge University Press, New York, 1997).

\bibitem{Fang2023PRL}Y. Q. Fang, F. X. Sun, Q. Y. He, and Y. Q. Liu, Strong-field ionization of hydrogen atoms with quantum light, \href{https://doi.org/10.1103/PhysRevLett.130.253201}{Phys. Rev. Lett. \textbf{130}, 253201 (2023)}.

\bibitem{Dean2025PRA}J. Rivera-Dean, P. Stammer, C. Figueira de Morisson Faria, and M. Lewenstein,  Microscopic analysis of above-threshold ionization driven by squeezed light, \href {https://doi.org/10.1103/hb3n-h2zy}{Phys. Rev. A \textbf{112}, 063101 (2025)}.

\bibitem{Liu2025PRL}H. Liu, H. Zhang, X. Wang, and J. Yuan, Atomic double ionization with quantum light, \href{https://doi.org/10.1103/PhysRevLett.134.123202}{Phys. Rev. Lett. \textbf{134}, 123202 (2025)}.

\bibitem{Dean2025PRL} J. Rivera-Dean, P. Stammer, M. F. Ciappina, and M. Lewenstein, Structured squeezed light allows for high-harmonic generation in classical forbidden geometries, \href {https://doi.org/10.1103/4hdl-bdwj}{Phys. Rev. Lett. \textbf{135}, 013801 (2025)}.

\bibitem{Wang2025PRAL}S. J. Wang, X. Y. Lai, and X. J. Liu, Attosecond pulse synthesis from high-order harmonic generation in intense squeezed light, \href{https://doi.org/10.1103/4x11-phs2 }{Phys. Rev. A \textbf{112}, L011102 (2025)}.

\bibitem{FWang2025PRA}F. Wang, C. Yang, X. Cui, L. He, T. Ou, R.-B. Jin, Q. Liao, P. Lan, and P. Lu, Quantum path control in high-order harmonic generation via squeezed light, \href{https://doi.org/10.1103/hph3-kzb2}{Phys. Rev. A \textbf{112}, 043119 (2025)}.

\bibitem{Manceau2019PRL}M. Manceau, K. Y. Spasibko, G. Leuchs, R. Filip, and  M. V. Chekhova, Indefinite-mean pareto photon distribution from amplified quantum noise, \href{https://doi.org/10.1103/PhysRevLett.123.123606}{Phys. Rev. Lett. \textbf{123}, 123606 (2019)}.

\bibitem{Kern2026Optica}Y. Kern, I. Nisim, M. Birk, A. Rasputnyi, D. Behar, Z. Chen, I. Kaminer, P. Sidorenko, O. Cohen, and M. Kr\"{u}ger, Single-shot pulse retrieval of femtosecond bright squeezed vacuum, \href{https://doi.org/10.1364/OPTICA.580767}{Optica \textbf{13}, 395 (2026)}.

\bibitem{Lyu2026US}Z. Lyu, S. Du, J. Li, H. Liu, F. Sun, Q. He, M. Ciappina, and Y. Liu, Generation of single-mode and multimode bright squeezed vacuum above $10^{14}$ photons. \href{https://doi.org/10.34133/ultrafastscience.0175}{Ultrafast Sci. 6, 0175 (2026)}.

\bibitem{Jiang2026Nature}Z. Jiang, S. Pan, J. Chen, M. Zhu, C. Zhao, Y. Wang, R. Zhang, J. Lu, L. Han, S. Xiong, D. Wu, W. Li, S. Jiang, H. Ni, and J. Wu, Nonlinear atomic tunnelling boosted by bright squeezed vacuum,  \href{https://doi.org/10.1038/s41586-026-10485-9} {Nature (London) \textbf{654}, 356 (2026)}.

\bibitem{Heimerl2025}J. Heimerl, A. Rasputnyi, J. P\"{o}lloth, S. Meier, M. Chekhova and P. Hommelhoff, Quantum light drives electrons strongly at metal needle tips, \href {https://doi.org/10.1038/s41567-025-03087-1}{Nat. Phys. 21, 1899 (2025)}.

\bibitem{Habibovic2025PRA}D. Habibovi\'{c} and D. B. Milo\v{s}evi\'{c}, Intensity-dependent enhancements in strong-field ionization by quantum light, \href {https://doi.org/10.1103/1fsq-ffsv}{Phys. Rev. A \textbf{112}, L051103 (2025)}.

\bibitem{Wang2023PRA}S. J. Wang and X. Y. Lai, High-order above-threshold ionization of an atom in intense quantum light, \href{https://doi.org/10.1103/PhysRevA.108.063101}{Phys. Rev. A \textbf{108}, 063101 (2023)}.

\bibitem{Lemieux2025NP}S. Lemieux, S. A. Jalil, D. N. Purschke, N. Boroumand, T. J. Hammond, D.  Villeneuve, A. Naumov, T. Brabec, and G. Vampa, Photon bunching in high-harmonic emission controlled by quantum light,  \href {https://doi.org/10.1038/s41566-025-01673-6}{Nat. Photon. \textbf{19}, 767 (2025)}.

\bibitem{Tzur2025}M. Even Tzur, C. Mor, N. Yaffe, M. Birk, A. Rasputnyi, O. Kneller, I. Nisim, I. Kaminer, M. Kr\"{u}ger, N. Dudovich, and O. Cohen, Measuring and controlling the birth of quantum attosecond pulses, \href {https://doi.org/10.48550/arXiv.2502.09427}{arXiv:2502.09427 (2025)}.

\bibitem{Wang2026PRA}Y.-B. Wang, Z.-W. Ding, M. F. Ciappina, and X.-B. Bian, Broadband quantum terahertz wave generation in laser-induced plasmas, \href{https://doi.org/10.1103/nssq-kk2g}{Phys. Rev. A \textbf{113}, L021501 (2026)}.

\bibitem{Kim1989PRA}M. S. Kim, F. A. M. De Oliveira, and P. L. Knight, Properties of squeezed number states and squeezed thermal states, \href{https://doi.org/10.1103/PhysRevA.40.2494}{Phys. Rev. A  \textbf{40}, 2494 (1989)}.

\bibitem{Glauber1963PR}R. J. Glauber, The quantum theory of optical coherence, \href{https://doi.org/10.1103/PhysRev.130.2529}{Phys. Rev. \textbf{130}, 2529 (1963)}.

\bibitem{ZhouPRA2009}Z. Zhou, D. Zhang, Z. Zhao, and J. Yuan, Terahertz emission of atoms driven by ultrashort laser pulses, \href{https://doi.org/10.1103/PhysRevA.79.063413}{Phys. Rev. A \textbf{79}, 063413 (2009)}.

\bibitem{Atanasov1996PRL}R. Atanasov, A. Hach\'{e}, J. L. P. Hughes, H. M. van Driel, and J. E. Sipe, Coherent control of photocurrent generation in bulk semiconductors, \href{https://doi.org/10.1103/PhysRevLett.76.1703}{Phys. Rev. Lett. \textbf{76}, 1703 (1996)}.

\bibitem{Hache1998IEEE}A. Hache, J. E. Sipe, and H. M. van Driel,  Quantum interference control of electrical currents in GaAs, \href{https://doi.org/10.1109/3.687857 }{IEEE J. Quantum Electron. \textbf{34}, 1144 (1998)}.

\bibitem{Duc2005PRL} H. T. Duc, T. Meier, and S. W. Koch, Microscopic analysis of the coherent optical generation and the decay of charge and spin currents in semiconductor heterostructures, \href{https://doi.org/10.1103/PhysRevLett.95.086606}{Phys. Rev. Lett. \textbf{95}, 086606 (2005)}.

\bibitem{Xie2006PRL}X. Xie, J. Dai, and X.-C. Zhang, Coherent control of THz wave generation in ambient air, \href{https://doi.org/10.1103/PhysRevLett.96.075005}{Phys. Rev. Lett. \textbf{96}, 075005 (2006)}.

\bibitem{MollowPR}B. R. Mollow, Two-photon absorption and field correlation functions, \href{https://doi.org/10.1103/PhysRev.175.1555}{Phys. Rev. \textbf{175}, 1555 (1968)}.

\bibitem{Jechow2013NP}A. Jechow, M. Seefeldt, H. Kurzke, A. Heuer, and R. Menzel, Enhanced two-photon excited fluorescence from imaging agents using true thermal light, \href{https://doi.org/10.1038/nphoton.2013.271}{Nat. Photon. \textbf{7}, 973 (2013)}.

\bibitem{Spasibko2017PRL}K. Y. Spasibko, D. A. Kopylov, V. L. Krutyanskiy, T. V. Murzina, G. Leuchs, and M. V. Chekhova, Multiphoton effects enhanced due to ultrafast photon-number fluctuations, \href{https://doi.org/10.1103/PhysRevLett.119.223603}{Phys. Rev. Lett. \textbf{119}, 223603 (2017)}.

\bibitem{Janszky1987PRA}J. Janszky and Y. Yushin, Many-photon processes with the participation of squeezed light, \href{https://doi.org/10.1103/PhysRevA.36.1288}{Phys. Rev. A \textbf{36}, 1288 (1987)}.


\bibitem{Tien1999PRL}A.-C. Tien, S. Backus, H. Kapteyn, M. Murnane, and G. Mourou, Short-pulse laser damage in transparent materials as a function of pulse duration, \href{https://doi.org/10.1103/PhysRevLett.82.3883}{Phys. Rev. Lett. \textbf{82}, 3883 (1999)}.


\bibitem{Helmch2005NM} F. Helmchen and W. Denk, Deep tissue two-photon microscopy, \href {https://doi.org/10.1038/nmeth818}{Nat. Methods \textbf{2}, 932 (2005)}.

\bibitem{Horton2013NP}N. G. Horton, K. Wang, D. Kobat, C. G. Clark, F. W. Wise, C. B. Schaffer, and C. Xu, In vivo three-photon microscopy of subcortical structures within an intact mouse brain, \href{https://doi.org/10.1038/nphoton.2012.336}{Nat. Photon. \textbf{7}, 205 (2013)}.









\end{thebibliography}
\end{document}